\documentclass[10pt,conference]{IEEEtran}
\IEEEoverridecommandlockouts

\usepackage{cite}
\usepackage{amsmath,amssymb,amsfonts}
\usepackage{graphicx}
\usepackage{textcomp}
\usepackage{xcolor}
\usepackage{multirow}
\usepackage{booktabs}
\usepackage{tcolorbox}
\tcbuselibrary{skins}
\usepackage{makecell}
\usepackage{float}
\usepackage{algorithm}
\usepackage{algpseudocode}
\usepackage{listings}
\usepackage{caption}
\usepackage{hyperref}

\def\BibTeX{{\rm B\kern-.05em{\sc i\kern-.025em b}\kern-.08em
    T\kern-.1667em\lower.7ex\hbox{E}\kern-.125emX}}
\makeatletter
\def\@IEEEsectpunct{.\ }
\makeatother
\begin{document}

\title{CANVAS: Exploring LLM-Assisted Model-Driven Engineering for Transactional Business Logic
}

\author{
\IEEEauthorblockN{
Kunyi Li\IEEEauthorrefmark{1},
Zhitao Wang\IEEEauthorrefmark{2},
Long Wang\IEEEauthorrefmark{2},
Sai Wu\IEEEauthorrefmark{1},
Luyang Cao\IEEEauthorrefmark{2},\\
Ziming Liu\IEEEauthorrefmark{2},
Fangwen Mu\IEEEauthorrefmark{2},
Jiameng Bai\IEEEauthorrefmark{1},
Xiu Tang\IEEEauthorrefmark{1},
and Jun Zhou\IEEEauthorrefmark{2}
}

\IEEEauthorblockA{
\IEEEauthorrefmark{1}
Zhejiang University, Hangzhou, Zhejiang, China\\
\{lkyzju, wusai, baijiameng, tangxiu\}@zju.edu.cn
}

\IEEEauthorblockA{
\IEEEauthorrefmark{2}
WeChat Pay, Tencent Inc., Shenzhen, Guangdong, China\\
\{zhitaowang, oliverlwang, lucascao, simonzmliu,
fangwenmu, anderszhou\}@tencent.com
}

\thanks{Kunyi Li and Zhitao Wang contributed equally to this research.}
\thanks{Long Wang and Sai Wu are the corresponding authors
(oliverlwang@tencent.com; wusai@zju.edu.cn).}
}

\maketitle

\newcommand{\sysname}{\textsc{CANVAS}}
\newcommand{\wxp}{WeChat Pay}
\newcommand{\enhancedUML}{Enhanced UML}
\DeclareRobustCommand{\agentname}{SGCA}
\DeclareRobustCommand{\agentfullname}{Specification-Guided Coding Agent}

\begin{abstract}
Preserving design knowledge in explicit artifacts supports a shared understanding of software systems and provides a foundation for their continued evolution. Model-Driven Engineering (MDE) gives these artifacts a direct role in implementation, but generating detailed business logic requires substantial modeling and tooling support. We present \textsc{\sysname}, an LLM-assisted MDE approach developed within WeChat Pay. Engineers express domain structure, workflows, and business rules through Enhanced UML class and sequence diagrams. CANVAS renders these designs into a step-partitioned workspace for a \agentfullname{} (\agentname{}) to implement transactional handlers. We conduct an offline evaluation on 15 C++ handlers drawn from WeChat Pay's production system, using five agent harnesses, three design-artifact conditions, and two LLMs. Workspaces constructed from Enhanced UML support high functional correctness across several harnesses and achieve higher observed CPR and lower token consumption than the evaluated natural-language artifacts. Further analyses link information completeness and agent orchestration to generation outcomes; a two-handler ablation finds substantial token savings with Selective Context Pruning under Sonnet, comparable token costs under Opus, and mixed correctness differences. These findings support the feasibility of using explicit designs to connect LLM-based code generation with enterprise domain knowledge and implementation constraints.
\end{abstract}

\section{Introduction}
\label{sec:introduction}
Preserving design knowledge in explicit artifacts is a longstanding concern in software engineering~\cite{parnas1986rational, potts1988reasons, jansen2005decisions}. In large-scale systems such as WeChat Pay, business rules, workflow constraints, and interface contracts encode domain knowledge accumulated over years of development. When this knowledge is incompletely documented, engineers must recover intended behavior and its underlying constraints from the implementation~\cite{lethbridge2003documentation, aghajani2019documentation}.

LLM-based coding makes this longstanding challenge more pressing. Conversational development practices such as vibe coding allow developers to delegate implementation to an LLM through natural-language prompts~\cite{karpathy2025vibe, sarkar2025vibe}. When design decisions remain dispersed across these interactions, faster code production can leave a growing implementation without an explicit account of its intended behavior. Improving generation capability alone does not ensure that the design knowledge behind the code is captured in a form that can be reviewed and reused.

Model-Driven Engineering (MDE) offers a way to preserve this knowledge by treating models as primary engineering artifacts from which implementations are derived~\cite{brambilla2017mdse, mda2014omg, stahl2006mdd}. Putting this approach into practice for detailed business logic, however, requires sufficiently precise models and transformation tooling suited to the target environment. The modeling expertise and tooling effort needed to establish this infrastructure create substantial adoption challenges~\cite{bucchiarone2020grand, hutchinson2011empirical}.

LLMs create an opportunity to address these practical barriers: they can interpret natural-language business rules alongside structured models and adapt the generated implementation to the target framework. This enables LLM-assisted MDE in which explicit designs guide implementation without requiring every business rule to have fully executable model semantics. UML provides an established foundation for modeling system structure and behavior~\cite{omg2017uml, dobing2006uml}, and recent studies demonstrate its potential for guiding LLM-based code generation~\cite{wan2026structgen, sadik2024amdd}. The practical question is how to make UML-based designs actionable for reliable code generation within an industrial workflow. At \wxp{}, UML is widely used for business analysis and design, providing an established modeling practice on which to build this investigation.

In this paper, we present \textsc{\sysname}, an LLM-assisted MDE approach developed within \wxp{}.
We focus on \emph{transactional handlers}: components that orchestrate downstream services, enforce business constraints, and execute multi-step workflows. \textsc{\sysname} comprises three components (Figure~\ref{fig:framework}): \textbf{(1) Enhanced UML} extends UML class and sequence diagrams with domain concepts, rule tables, and data-dependency edges; \textbf{(2) Specification Construction} renders these design elements into a partitioned agent workspace; and \textbf{(3) \agentfullname{} (\agentname{})} generates handler code using a focused tool set and Selective Context Pruning.

Our objective is to assess the feasibility of generating transactional business logic from prepared Enhanced UML designs, measuring functional correctness and generation-stage resource consumption. We evaluate this workflow offline by regenerating 15 C++ handlers from \wxp{}'s production system, using five agent harnesses and two LLMs. Enhanced UML workspaces support high test pass rates across harnesses and higher observed CPR at lower token consumption than the evaluated natural-language artifacts. Trace analysis identifies orchestration overhead, while context pruning substantially reduces tokens under Sonnet but yields comparable costs under Opus. These results provide a foundation for future work on end-to-end efficiency.

Our contributions are as follows:
\begin{itemize}
\item We present \textsc{\sysname}, an LLM-assisted MDE workflow for transactional business logic combining \emph{Enhanced UML}, a step-partitioned specification-construction pipeline, and \agentname{} with Selective Context Pruning.
\item We report an offline evaluation across 15 handlers drawn from a production payment system, five agent harnesses, three design-artifact conditions, and two LLMs. The results characterize functional correctness, failure modes, and generation-stage resource consumption associated with the design artifacts, agent harnesses, and context-management strategies.
\item We identify implications for LLM-assisted MDE in industrial settings: explicit designs can connect LLM-based implementation with enterprise domain knowledge, interface contracts, and framework conventions. Building on our implementation and evaluation, we outline opportunities to extend this approach through assisted design creation, design recovery, and bidirectional design--code synchronization.
\end{itemize}

\section{Related Work}
\label{sec:related}

\subsection{Design Artifacts and Vibe Coding}

Design documentation preserves the rationale behind an implementation~\cite{parnas1986rational, potts1988reasons}. Jansen and Bosch~\cite{jansen2005decisions} identify the loss of architectural knowledge when design decisions lack an explicit representation. Tang et al.'s practitioner survey finds that developers value design rationale but face barriers to documenting and using it~\cite{tang2006rationale}; Aghajani et al.~\cite{aghajani2019documentation} characterize broader documentation problems, including missing and inaccurate content. Vibe coding brings renewed urgency to this concern as implementation is increasingly delegated through natural-language interaction~\cite{karpathy2025vibe, sarkar2025vibe}. Industrial observations motivating Kiro identify undocumented assumptions and decisions as obstacles to understanding the resulting system design~\cite{amazonkiro2025}. Similarly, Lahiri argues that AI-generated code amplifies the gap between informal intent and precise program behavior, motivating explicit, checkable specifications~\cite{lahiri2026intent}.

\subsection{Model-Driven Engineering}

Traditional MDE relies on explicit model semantics and transformation rules to derive implementations~\cite{brambilla2017mdse, stahl2006mdd}. Structural models support the generation of classes and interfaces, while executable modeling approaches such as fUML extend this capability to behavioral logic by defining how model elements execute~\cite{omg2016fuml}. Generating complete business behavior therefore requires both sufficiently detailed models and tools that support their semantics. Industrial studies and research assessments identify the modeling expertise, tool support, and organizational integration needed to establish this infrastructure as recurring adoption challenges~\cite{hutchinson2011empirical, whittle2014practice, bucchiarone2020grand}.

\subsection{Structured Inputs for LLM-Based Code Generation}

Prior work has explored how to guide LLM-based code generation with inputs that go beyond unstructured natural-language descriptions. Spec-driven development (SDD) workflows, including Kiro, Spec Kit, and OpenSpec, organize requirements into explicit specifications, design descriptions, and implementation tasks~\cite{amazonkiro2025, speckit2025, openspec2025}. Related approaches include Wei's progressive refinement of requirements into object-oriented designs, tests, and code~\cite{wei2024requirements}, and ArchCode's use of extracted and inferred requirements to guide generation and test-based candidate selection~\cite{han2024archcode}. These approaches emphasize making requested functionality explicit and actionable for LLM-based implementation.

Other studies combine explicit design models with LLM-based code generation. StructGen constructs UML activity diagrams to guide function-level implementation and refines designs and code using test feedback~\cite{wan2026structgen}. Sadik et al.\ combine UML, OCL constraints, and communication ontologies with GPT-4 to generate Java and Python implementations of an unmanned-vehicle fleet system~\cite{sadik2024amdd}. These studies demonstrate the potential of generation from design models, but their evaluations address different questions: StructGen assesses function-level generation on public benchmarks, while Sadik et al.\ examine code complexity and interaction behavior across the two implementations.

Our prior work, UML2Dep~\cite{mao2025datadep}, introduced enhanced sequence diagrams with decision tables and API specifications, together with data-dependency inference. \textsc{\sysname} builds on this modeling and dependency-inference foundation to construct a step-partitioned agent workspace and integrate it with a coding harness. Our evaluation examines functional correctness and generation costs across design artifacts, harnesses, and context-management strategies, complemented by experience integrating the workflow into industrial development at \wxp{}.

\section{Approach: \textsc{\sysname}}
\label{sec:approach}

\begin{figure*}[t]
\centering
\includegraphics[width=\textwidth]{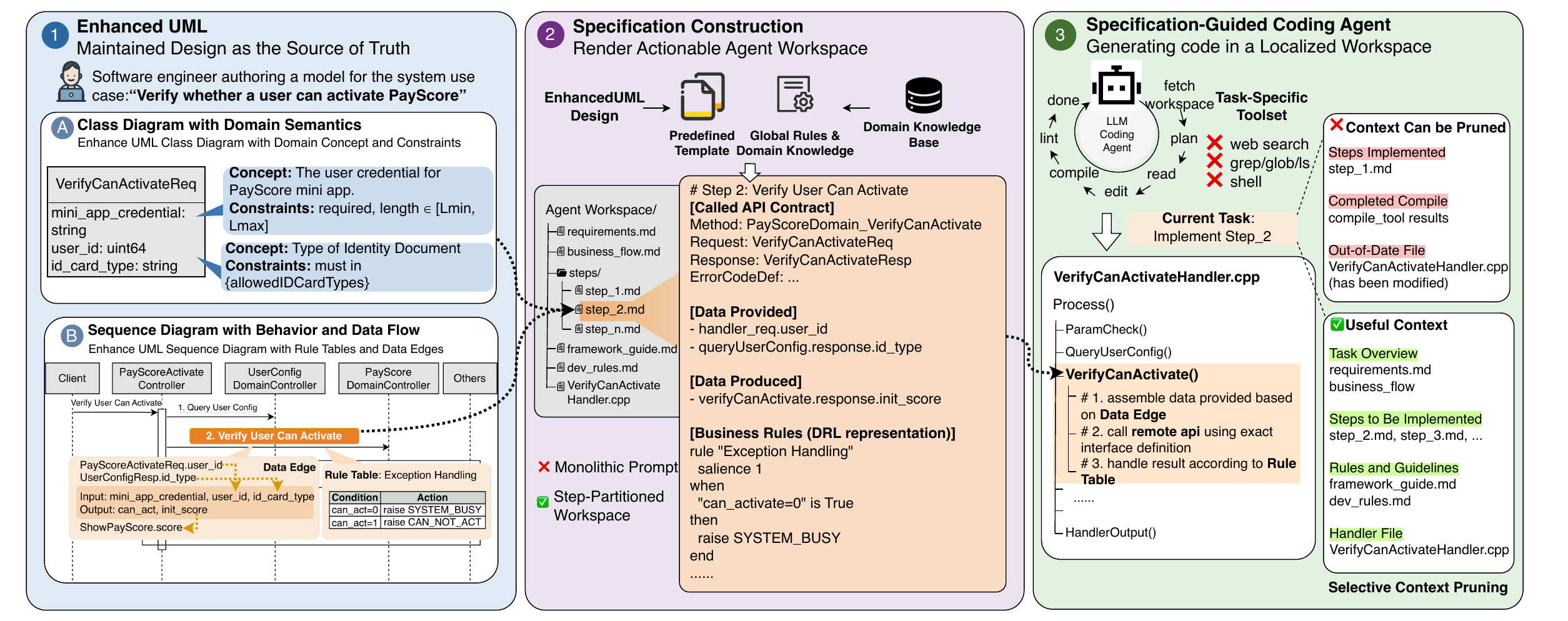}
\caption{Overview of \textsc{\sysname}'s design-to-code workflow. (1) Engineers model domain structure and business workflows using Enhanced UML class and sequence diagrams, with explicit domain concepts, business rules, and data dependencies. (2) Specification Construction combines these design elements with selected framework guidance to build a workspace containing shared specifications, step-specific files, and a handler skeleton. (3) \agentname{} implements the handler using a focused tool set and Selective Context Pruning. The highlighted example traces selected fields and rules of Step~2 from its UML representation through its specification to the corresponding handler function.}
\label{fig:framework}
\end{figure*}

\textsc{\sysname} generates transactional handler code from explicit UML-based designs. Figure~\ref{fig:framework} illustrates the workflow using a payment-service handler step that invokes a downstream API, checks its result, and exposes selected response fields to later steps. The following subsections describe the design representation, its translation into an agent workspace, and generation with \agentname{}.

The implementation builds on \wxp{}'s existing UML modeling practice. Engineers construct or refine class and sequence diagrams for a system use case, then initiate generation through the CANVAS front-end. CANVAS constructs the agent workspace, invokes \agentname{}, and writes the generated code to the engineer's development environment for inspection.

\subsection{Enhanced UML}
\label{sec:enhanced_uml}

Standard UML provides a widely used foundation for software design~\cite{omg2017uml}, but ordinary class and sequence diagrams leave much implementation behavior outside the model~\cite{bucchiarone2020grand, omg2016fuml}. For transactional handlers, \enhancedUML{} adds annotations for information used by the generation workflow.

\subsubsection{Class Diagrams with Domain Semantics}
\label{sec:euml_class}

Engineers use class diagrams to define the domain structure involved in a use case. An attribute signature such as \texttt{string id} records a technical type but leaves its business meaning and admissible values implicit. OCL can express constraints formally, but authoring them requires additional modeling expertise~\cite{cabot2012object}. \enhancedUML{} instead draws on the shared vocabulary already maintained through \wxp{}'s Domain-Driven Design practice~\cite{evans2003ddd}.

Each attribute is represented as:
$$\langle \mathit{name}, \mathit{type}, \mathit{concept}, \mathit{constraints}\rangle.$$

The \emph{concept} binds the attribute to a canonical term from the enterprise dictionary, distinguishing values that share a technical type. The \emph{constraints} record enumeration members, numerical bounds, length limits, format requirements, and requiredness.

For the running example in Figure~\ref{fig:framework}, a mini-app login credential field is typed as a \texttt{string}, bound to the corresponding domain concept, and constrained by a valid length range.

\subsubsection{Sequence Diagrams with Behavior and Data Flow}
\label{sec:euml_sequence}

Sequence diagrams model interactions and message order, while parameter validation, conditional behavior, and data transformations are often expressed elsewhere. \enhancedUML{} associates such information with an implementation step represented as:
$$\langle \mathit{id}, \mathit{stepType}, \mathit{contract}, \mathit{ruleTable}, \mathit{dataEdges}\rangle.$$

In this representation, \emph{stepType} distinguishes functional steps from control steps, such as \texttt{alt}/\texttt{loop} fragments. Functional steps may invoke a downstream API, whose signature is recorded in \emph{contract}; control steps organize branches or repetition and need not have an API contract. The ordered, nested step structure preserves the workflow's control flow. We augment these steps with two mechanisms:

\begin{itemize}
  \item \textbf{Rule Tables (Authored Logic Constraints):} A \emph{Rule Table} attaches business rules to a sequence step. Each row specifies a condition and an action, expressed in natural language with references to relevant data fields and values. Rows have decreasing priority from top to bottom and use first-match semantics: only the action of the first row whose condition holds is executed, and the remaining rows in that table are skipped. For example, the rule table attached to Step~2 in Figure~\ref{fig:framework} specifies that a \texttt{SYSTEM\_BUSY} error should be raised when \texttt{can\_activate} (abbreviated as \texttt{can\_act} in the diagram) equals zero. The same format captures parameter validation, response checks, and data assignments. During specification construction, rows are rendered as \texttt{when}/\texttt{then} clauses in a textual Drools Rule Language (DRL) representation with descending \texttt{salience} values.

  \item \textbf{Data Edges (Automated Data Provenance):} Building on our prior work~\cite{mao2025datadep}, \enhancedUML{} incorporates automatically resolved \emph{Data Edges} to record the provenance of values across steps. Their endpoints include API fields and data referenced or assigned in rule tables. Thus, an API response can supply a rule condition or action, and a value assigned by a rule table can supply a downstream API parameter. These edges make the data dependencies of both API calls and authored business logic explicit, reducing data-flow inference during generation.
\end{itemize}

Together, these extensions reduce the dependencies and rule interpretations left to the LLM and narrow the gap between interaction modeling and code generation.

\subsection{Specification Construction}
\label{sec:spec_construction}

The construction pipeline translates the design into an \emph{agent workspace}: a directory containing textual specifications, framework guidance, and a C++ skeleton. Separating shared guidance from step-specific specifications lets the agent retrieve information as needed, following the principle of prompt decomposition~\cite{khot2022decomposed}.

The target handlers implement business workflows by composing downstream capabilities through defined interfaces. Enhanced UML captures the contracts, rules, and dependencies, while a framework knowledge base supplies usage guidance. The knowledge base covers API invocation, entity and repository operations, error handling, and parallel execution. The pipeline selects relevant documentation based on the types of UML elements and the types of APIs they invoke; for example, a parallel fragment loads concurrent-routing guidance. Together, these sources allow the pipeline to assemble the information needed to implement the target handler without repository-wide exploration.

Algorithm~\ref{alg:spec_construction} assembles the workspace in Table~\ref{tab:workspace-schema}, combining each step's contract and rules with the data it requires and supplies. Figure~\ref{fig:framework} illustrates the resulting \texttt{step\_2.md}. Control steps are retained in the nested business flow, with their conditions and routing rules rendered in the corresponding step files. Given a design with resolved data edges, construction uses predefined templates and document-selection rules without further LLM inference. A sanitized example workspace is included in the artifact linked in the \hyperref[sec:data-availability]{Data Availability} statement.

\begin{table}[htbp]
\centering
\caption{Agent workspace generated from Enhanced UML.}
\label{tab:workspace-schema}
\small
\begin{tabular}{@{}p{0.44\columnwidth}p{0.51\columnwidth}@{}}
\toprule
\textbf{Workspace file} & \textbf{Main content} \\
\midrule
\texttt{requirements.md} & Target handler, entry API contract, error codes, and workspace index \\
\texttt{business\_flow.md} & Ordered business steps and nested control structure \\
\texttt{steps/step\_\{id\}.md} & Step goal, called API contract, required upstream data, provided downstream data, rule table, and constraints \\
\texttt{framework\_guide.md} & Framework usage guidance selected from the knowledge base \\
\texttt{development\_rules.md} & Coding rules, exception routing, and implementation constraints \\
\texttt{handler\_\{api\}.cpp} & Compilable C++ skeleton to be completed by the agent \\
\bottomrule
\end{tabular}
\end{table}

\begin{algorithm}[htbp]
\caption{Construction of the Agent Workspace}
\label{alg:spec_construction}
\small
\begin{algorithmic}[1]
\Require Design $D$ with resolved data edges; framework knowledge base $K$; rendering templates $T$
\Ensure Agent workspace $W$
\State Initialize $W$ with the handler skeleton and nested business flow from $D$ using $T$
\State $G \gets$ shared error-handling guidance from $K$
\For{each workflow step $s$ in $D$}
    \State $A_s \gets$ data edges supplying $s$'s API parameters
    \State $R_s \gets$ data edges supplying $s$'s rule conditions and actions
    \State $I_s \gets A_s \cup R_s$, annotated with source steps, field definitions, and domain constraints
    \State $O_s \gets$ fields supplied by $s$ to other steps, collected from their incoming data edges
    \State $B_s \gets$ rule-table rows rendered as prioritized \texttt{when}/\texttt{then} clauses with first-match semantics
    \State Render \texttt{steps/step\_\{id\}.md} using $T$: step goal, contract (if any), $I_s$, $O_s$, and $B_s$
    \State $G \gets G \cup$ documentation selected from $K$ by $s$'s element type and invoked API type
\EndFor
\State Write deduplicated $G$ to \texttt{framework\_guide.md} and instantiate \texttt{development\_rules.md} from $T$
\State Write \texttt{requirements.md}: entry contract, error codes, and an index of the workspace files
\State \Return $W$
\end{algorithmic}
\end{algorithm}

\subsection{\agentfullname}
\label{sec:code_generation}

\agentname{} completes the handler skeleton using the contracts, rules, and dependencies assembled in the workspace. Its harness focuses on two concerns: limiting unnecessary actions and retaining context relevant to the remaining work.

\subsubsection{Focused Tool Set}
\label{sec:tool_set}

Tool-interface design affects coding-agent behavior and performance~\cite{yang2024sweagent}. Generic systems such as OpenHands~\cite{wang2024openhands} and OpenCode~\cite{opencode2025} expose a diverse set of tools, including repository search and shell execution, to support open-ended development. In our workflow, the implementation target and its specifications are assembled before generation. We therefore tailor \agentname{}'s interfaces to retrieving these specifications, implementing the handler, and checking the result. RQ3~(Section~\ref{sec:rq3}) examines the resulting interaction costs alongside those of general-purpose harnesses.

The harness provides the following interfaces:
\begin{itemize}
    \item \textbf{Specification access:} \texttt{spec\_fetch} initializes the workspace for the designated design; \texttt{read\_file} returns the contents of a specified file.
    \item \textbf{Code editing:} \texttt{search\_replace} modifies a file by replacing a supplied source string with new text.
    \item \textbf{Verification:} \texttt{compile} builds the handler using its configured build environment and returns diagnostics; \texttt{read\_lints} reports violations of company C++ coding rules and excessive function complexity.
    \item \textbf{Execution control:} \texttt{todo\_write} maintains the implementation plan; \texttt{user\_request\_completed} reports completion status and a summary; \texttt{filter\_context} removes model-selected tool results from the active context (Section~\ref{sec:context_compression}).
\end{itemize}
Within this interface, the agent implements business steps as handler member functions, assembles their control flow in a skeleton handler function, and uses verification diagnostics to repair the code.

\subsubsection{Selective Context Pruning}
\label{sec:context_compression}

As generation proceeds, the context accumulates tool results such as read files, edits, and compiler diagnostics. Chronological compression prioritizes older interactions for summarization or removal. However, API contracts and shared rules read early may remain relevant throughout implementation. Compressing them based on age can discard details needed by unfinished steps. Selective Context Pruning instead lets the coding LLM select tool results for removal based on their relevance to the remaining implementation work.

When context utilization reaches a configured threshold (60\% of the 200K-token context window in our implementation), the harness asks the model to select results that are no longer needed and invokes \texttt{filter\_context} with their tool call IDs and a reason for removal. The harness replaces the selected results with short placeholders in subsequent requests, preserving unselected results verbatim. For example, completed-step specifications, resolved diagnostics, and superseded file contents are candidates for removal if they are no longer needed.

\subsection{Internal Testing}

During internal testing at \wxp{} from January 27 to July 29, 2026, 72 engineers used CANVAS across approximately 7,230 agent conversations, primarily to regenerate existing functionality. Requests covered 516 unique Enhanced UML sequence diagrams; engineers accepted generated code for 309.\footnote{Telemetry excludes automated benchmark, debugging, and testing traffic. Engineers and conversations count distinct authenticated users and sessions, respectively; each diagram is counted once.} Acceptance means retaining generated changes for possible further revision, not necessarily using them unchanged or deploying them. CANVAS has not been fully integrated into the production development workflow.

\section{Evaluation Setup}
\label{sec:experiment}

Our offline evaluation examines the feasibility of generating transactional business logic from prepared designs and the resource consumption during generation through four questions:

\begin{itemize}
\item \textbf{RQ1 (Functional Correctness Across Agent Harnesses):} How accurately do different agent harnesses implement the same Enhanced UML specifications?
\item \textbf{RQ2 (Design Artifacts):} How do the evaluated design artifacts differ in their support for code generation?
\item \textbf{RQ3 (Execution Efficiency):} Under the same Enhanced UML input, where do the execution costs of different agent harnesses arise?
\item \textbf{RQ4 (Context Management Strategy):} Within the same agent harness, how does context management strategy affect functional correctness and execution cost?
\end{itemize}

\subsection{Benchmark}
\label{sec:benchmark}

\begin{figure}[t]
\centering
\includegraphics[width=.7\columnwidth]{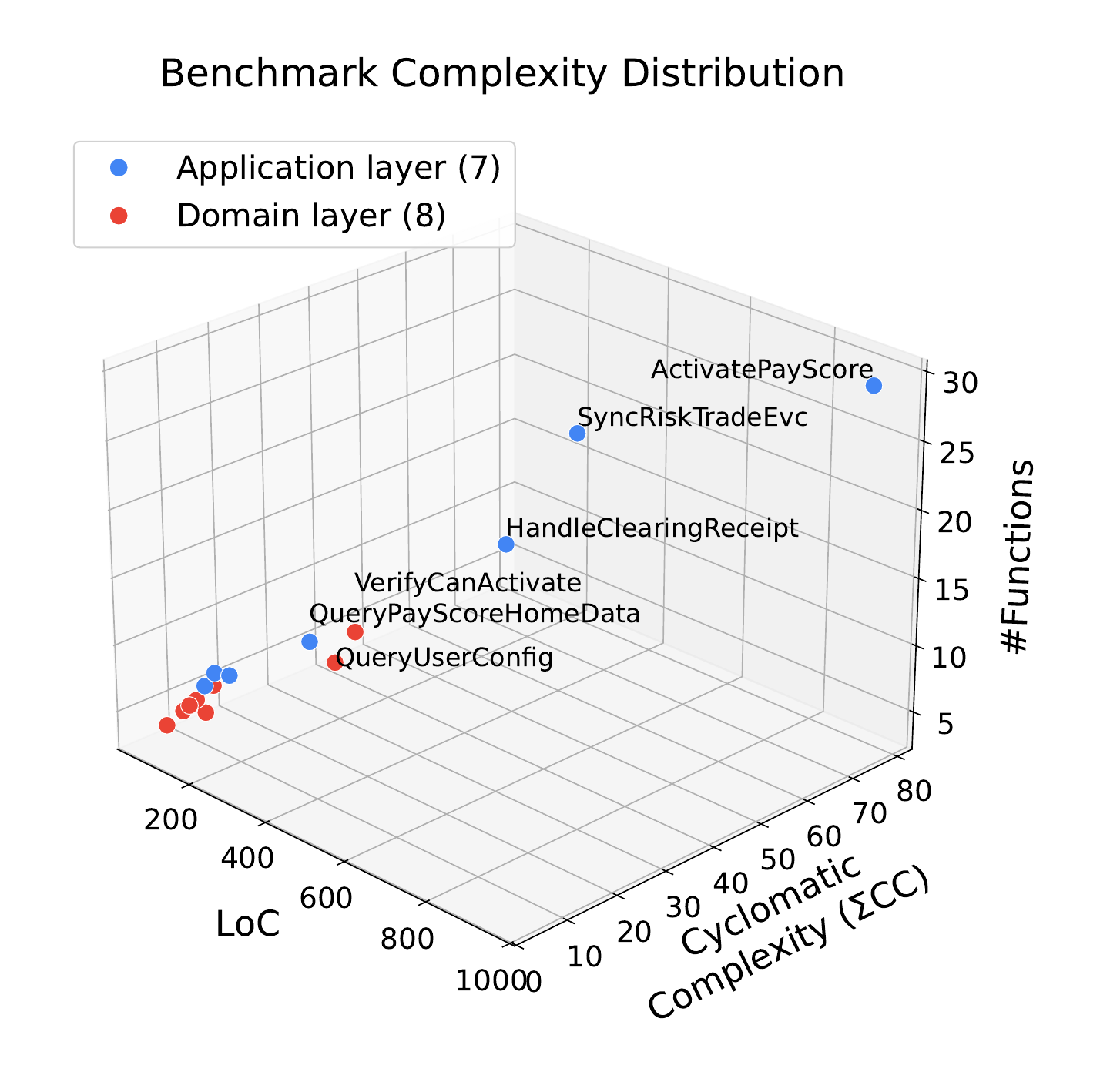}
\caption{Benchmark complexity. Each point denotes a handler; color indicates its architectural layer.}
\label{fig:benchmark}
\end{figure}

We construct a benchmark of 15 production C++ handlers from \wxp{}: seven application-layer orchestration handlers and eight domain-layer handlers~\cite{evans2003ddd}. As shown in Figure~\ref{fig:benchmark}, the handlers range from 71 to 948 lines of code, from 5 to 78 cumulative cyclomatic complexity ($\Sigma$CC), and from 4 to 29 functions. All cases correspond to existing interfaces. Engineers constructed the benchmark UML diagrams by modeling the business logic of the existing implementations and confirmed the inferred data-dependency edges before workspace construction. The benchmark evaluates regeneration of this functionality after design preparation; it does not measure the effort required to construct the models. Each handler has pre-existing production unit tests covering business conditions and downstream interactions. The test suites contain 128 test cases in total, averaging 8.53 per handler, 49 expect a zero error code and 79 expect a nonzero error code, covering 92.7\% of the decision rules\footnote{Across the 15 diagrams, we assessed 123 decision rules, and existing tests cover 114 rules.}. These tests constitute the functional oracle used throughout the evaluation. During generation, agents can read only the supplied workspace; neither the original handler implementation nor the unit tests are accessible. Unit tests are run separately for evaluation, and their results are not fed back to the agents.

\subsection{Agent harnesses and LLM models}
\label{sec:models}

We compare five agent harnesses: \agentname{}, Kilo Code~\cite{kilocode2025}, OpenCode~\cite{opencode2025}, OpenHands~\cite{wang2024openhands}, and Claude Code~\cite{anthropic2025claudecode}. To equip these agents with the same compilation capabilities, we configure Kilo Code, OpenCode, OpenHands and Claude Code with a compilation MCP so they can compile the generated code in the \wxp{} development environment as the \texttt{compile} tool in \agentname{}. All harnesses use a budget of 50 agent LLM calls and a 200K-token context window, with other parameters set to their defaults. Harness version information is provided in the artifact.

We evaluate each condition with Claude Opus 4.6 and Claude Sonnet 4.6~\cite{anthropic2025claude} with \texttt{max\_tokens} = 32,000, \texttt{thinking.type} = adaptive, \texttt{thinking effort} = high, \texttt{top\_p} = 1 and \texttt{temperature} = 1.

\subsection{Metrics}
\label{sec:metrics}

Functional correctness is measured by the following metrics:
\begin{itemize}
    \item \emph{Suite Pass Rate} (SPR), the fraction of runs whose complete unit-test suite executes successfully and passes;
    \item \emph{Micro Case Pass Rate} (Micro CPR), passed test cases divided by all test cases; and
    \item \emph{Handler-Macro CPR} (Macro CPR), the mean of the 15 per-handler CPRs.
\end{itemize}

Generation-stage resource consumption is characterized by total tokens, LLM calls, and tool calls. These metrics describe execution cost in terms of token traffic and interactions. Total tokens measure cumulative token usage across model calls. LLM calls count model invocations, while tool calls count recorded interactions with the harness tool set.

\section{Results}
\label{sec:results}

\subsection{RQ1: Functional Correctness Across Agent Harnesses}
\label{sec:rq1}

\paragraph{Setting}
For each handler, the five harnesses receive the same \enhancedUML{} workspace and task environment; only the harness changes. We evaluate each handler--model--harness configuration using five runs. After excluding eight confirmed infrastructure failures, 742 runs enter both RQ1 and RQ3.\footnote{Four OpenHands--Opus runs on \emph{ActivatePayScore} encountered API timeouts; four Claude Code--Opus runs on \emph{HandleClearingReceipt} lacked a generated build dependency. Each affected configuration has one analyzed run; all others have five.}

\begin{table}[t]
\centering
\caption{Functional correctness with the same \enhancedUML{} specifications. $N$ is the number of analyzed runs. OpenHands--Opus on \emph{ActivatePayScore} and Claude Code--Opus on \emph{HandleClearingReceipt} each have one run.}
\label{tab:rq1-overall}
\small
\begin{tabular}{lrrrr}
\toprule
\textbf{Harness} & $N$ & \textbf{SPR} & \textbf{Micro CPR} & \textbf{Macro CPR} \\
\midrule
\multicolumn{5}{l}{\textit{Opus}} \\
\midrule
\agentname{} & 75 & 0.960 & 0.994 & 0.985 \\
Kilo Code & 75 & 0.933 & 0.991 & 0.968 \\
OpenCode & 75 & 0.867 & 0.978 & 0.952 \\
OpenHands & 71 & 0.873 & 0.962 & 0.971 \\
Claude Code & 71 & 0.944 & 0.908 & 0.973 \\
\midrule
\multicolumn{5}{l}{\textit{Sonnet}} \\
\midrule
\agentname{} & 75 & 0.853 & 0.920 & 0.952 \\
Kilo Code & 75 & 0.880 & 0.969 & 0.982 \\
OpenCode & 75 & 0.893 & 0.983 & 0.980 \\
OpenHands & 75 & 0.867 & 0.961 & 0.962 \\
Claude Code & 75 & 0.853 & 0.672 & 0.894 \\
\bottomrule
\end{tabular}
\end{table}

\begin{figure*}[t]
    \centering
    \includegraphics[width=.8\textwidth]{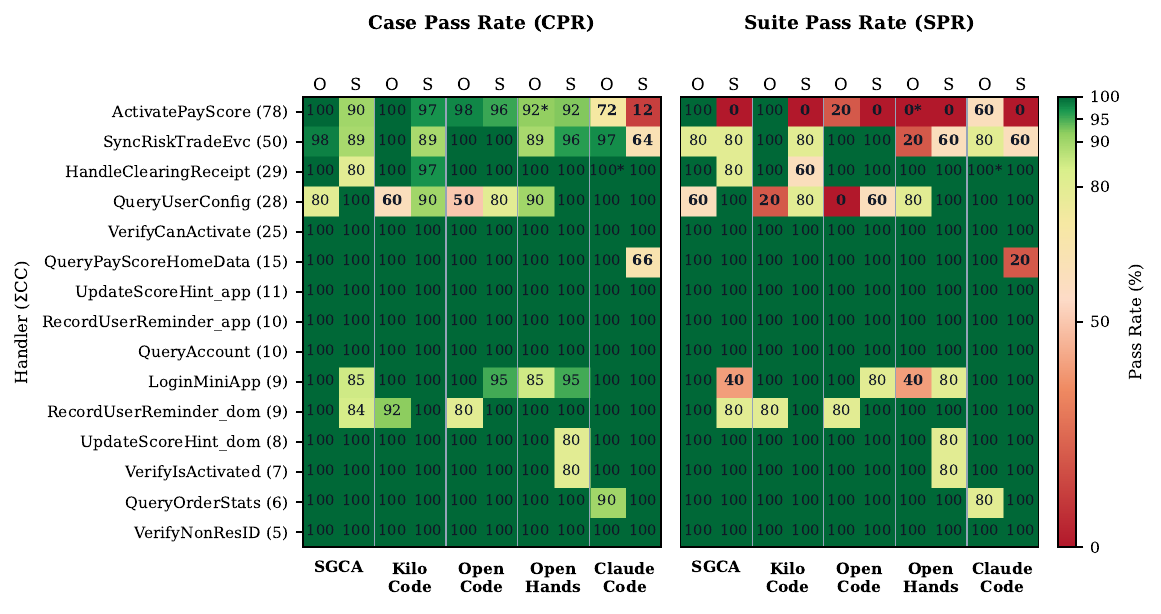}
    \caption{Functional correctness by handler, harness, and model. Cells report percentages: CPR (left) measures the proportion of test cases passed, while SPR (right) measures the proportion of runs passing the entire test suite. Within each harness, O and S denote Opus and Sonnet. The suffixes \texttt{\_app} and \texttt{\_dom} distinguish application- and domain-layer handlers. Rows are ordered by decreasing ground-truth cumulative cyclomatic complexity ($\Sigma$CC), shown in parentheses. Colors range from red (lower pass rates) to green (higher pass rates). Each cell aggregates five runs, except cells marked * (one run).}
    \label{fig:rq1-heatmap}
\end{figure*}

\paragraph{High correctness with localized run-to-run variation}
With Opus, all five harnesses achieve 90.8\%--99.4\% Micro CPR and 86.7\%--96.0\% SPR (Table~\ref{tab:rq1-overall}). Four Sonnet configurations also achieve high Micro CPR (92.0\%--98.3\%), while Claude Code falls to 67.2\%. Of the 150 handler--model--harness conditions, 115 pass all tests in every repeat, two yield identical but imperfect CPR across repeats, and 31 exhibit CPR variation; the remaining two have only one analyzed run each. Figure~\ref{fig:rq1-heatmap} locates recurring failures in complex handlers. The cases below illustrate omitted constraints, ambiguous rules, and interrupted execution.

\paragraph{Omitted constraints and ambiguous rules cause different failures}
In two Claude Code--Opus runs for \emph{ActivatePayScore}, the request to \texttt{QueryUserAuthenInfo} omits the required \texttt{comm\_req.source} field. Both implementations compile, but violate a downstream mock contract, failing 25 of 36 tests each. Here, generation fails to implement an explicit constraint.

By contrast, \emph{LoginMiniApp} has modest $\Sigma$CC but low SPR in several configurations because its design leaves the API-level manifestation of decryption failure ambiguous. Implementations interpret failure as either a stub exception or an empty response map, while the tests expect one interpretation. This case calls for clarifying the design itself.

\paragraph{Output truncation exposes a harness reliability issue}
Six Claude Code--Sonnet trajectories are interrupted when responses reach the 32K \texttt{max\_tokens} limit after extensive specification reading. Five do not pass the complete test suite, while one passes despite the interruption. As a diagnostic comparison, excluding only those five raises Macro/Micro CPR from 89.4\%/67.2\% to 93.1\%/87.3\%, and SPR from 85.3\% to 91.4\%; Table~\ref{tab:rq1-overall} includes all six interrupted runs. \agentname{} handles truncated responses by continuing the interaction and requiring an explicit \texttt{user\_request\_completed} action to signal completion.

\textbf{Takeaway.}
Enhanced UML workspaces support high correctness across several harnesses, but reliability also requires faithful implementation of constraints, unambiguous designs, and recovery from incomplete model responses.

\subsection{RQ2: Design Artifacts}
\label{sec:rq2}

\paragraph{Setting}
We compare \enhancedUML{}, Raw NL, and Spec-driven NL under the fixed \agentname{} harness. Two \wxp{} developers independently authored Raw NL prompts for implementing each existing interface with a vibe-coding agent, without restrictions on reference materials.

For each prompt, GitHub Spec Kit~\cite{speckit2025} uses Claude Opus 4.6 for specification, planning, and task decomposition. Its author answers clarification questions but cannot manually revise generated artifacts. The coding agent receives the entire feature directory, including \texttt{spec.md}, \texttt{plan.md}, \texttt{tasks.md}, and any supporting artifacts. Both NL conditions also receive the same handler skeleton, framework guidance, and development rules (Table~\ref{tab:workspace-schema}).

For each handler--model combination, we conduct five Enhanced UML runs and ten runs per NL condition, five per developer's artifact.\footnote{Seven Raw NL records are unavailable: one Opus run on \emph{QueryPayScoreHomeData} and six Sonnet runs on \emph{HandleClearingReceipt}. We analyze the available records.} Exact, one-sided Wilcoxon signed-rank tests pair handler-level means for higher CPR and lower token cost with Enhanced UML. Holm correction treats CPR and tokens as separate families, each comprising two models $\times$ two NL baselines.

\begin{table*}[t]
\centering
\caption{Design-artifact comparison under the same \agentname{} harness and a budget of 50 agent LLM calls. Tokens are handler-macro means; $p$-values are Holm-adjusted.}
\label{tab:rq2}
\small
\begin{tabular}{llrrrrl}
\toprule
\textbf{Model} & \textbf{Design artifact} & \textbf{Micro CPR} & \textbf{Macro CPR} & \textbf{Tokens (K)} & \textbf{Token ratio} & \textbf{Wilcoxon $p$ (CPR / Tokens)} \\
\midrule
\multirow{3}{*}{Opus}
    & \enhancedUML{} & \textbf{0.994} & \textbf{0.985} & \textbf{381.2} & 1.00$\times$ & -- \\
    & Raw NL & 0.716 & 0.866 & 797.5 & 2.09$\times$ & 0.070312 / 0.000122 \\
    & Spec-driven NL & 0.549 & 0.794 & 1057.1 & 2.77$\times$ & 0.031250 / 0.000122 \\
\midrule
\multirow{3}{*}{Sonnet}
    & \enhancedUML{} & \textbf{0.920} & \textbf{0.952} & \textbf{468.0} & 1.00$\times$ & -- \\
    & Raw NL & 0.662 & 0.830 & 837.7 & 1.79$\times$ & 0.070312 / 0.002686 \\
    & Spec-driven NL & 0.484 & 0.755 & 1248.1 & 2.67$\times$ & 0.031250 / 0.000122 \\
\bottomrule
\end{tabular}
\end{table*}

\begin{figure}[t]
    \centering
    \includegraphics[width=\columnwidth]{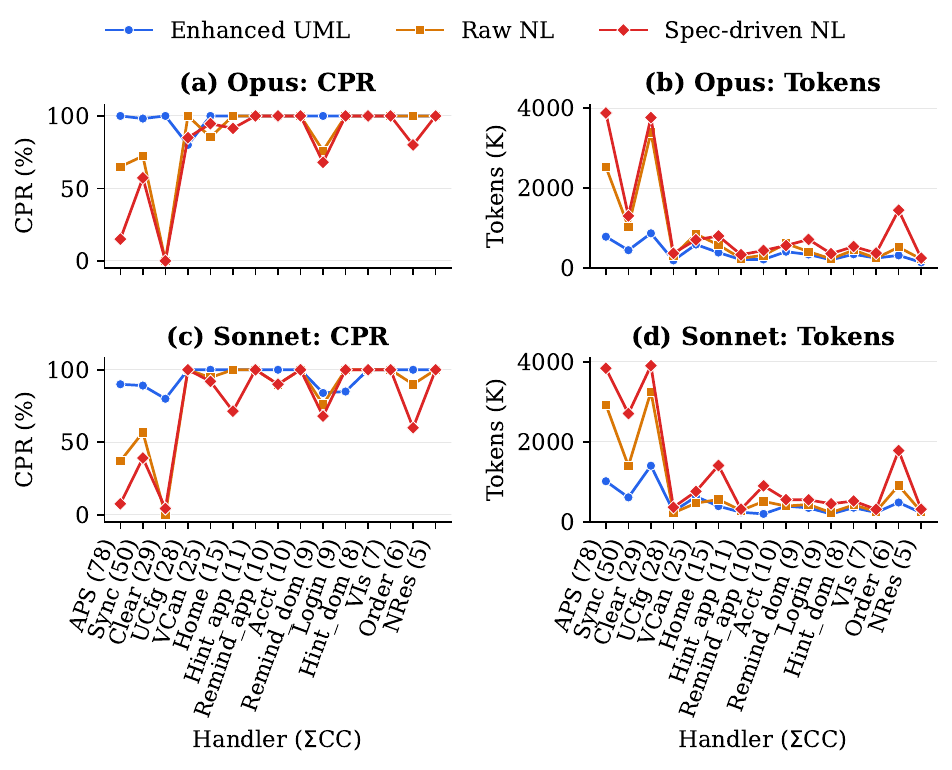}
    \caption{Per-handler CPR and token consumption for the three design artifacts with Opus (top) and Sonnet (bottom). Each column shares a vertical scale across models. Labels abbreviate the handlers in Figure~\ref{fig:rq1-heatmap}. Handlers are ordered by decreasing $\Sigma$CC.}
    \label{fig:rq2_per_handler_cpr}
\end{figure}

\paragraph{Enhanced UML yields higher correctness with fewer tokens}
Across both models, \enhancedUML{} achieves higher CPR than both NL baselines, significant after Holm correction against Spec-driven NL ($p=0.03125$) but not Raw NL ($p=0.07031$). Both baselines consume 1.79--2.77$\times$ as many tokens (all adjusted $p\leq0.0027$; Table~\ref{tab:rq2}). Figure~\ref{fig:rq2_per_handler_cpr} shows larger gaps on complex application handlers: \emph{ActivatePayScore}, \emph{SyncRiskTradeEvc}, and \emph{HandleClearingReceipt} have higher CPR and lower token consumption with \enhancedUML{} under either model. Simpler domain handlers are often implementable across all three artifacts. Enhanced UML's lower CPR with Sonnet on these complex handlers nevertheless shows that structured inputs do not eliminate model-dependent failures.

\paragraph{Artifact analysis identifies gaps in detailed contracts}
We use LLM-as-judge analysis~\cite{zheng2023judging} to examine information retention. Claude Sonnet 4.6 scores each \enhancedUML{} element as explicitly entailed (1), partially entailed (0.5), or absent or contradicted (0) in an NL artifact. The Design Element Retention Score (DERS) pools element-level judgments across evaluated artifacts and averages them overall or within each category. Raw NL retains workflow intents, actions, and branch conditions well ($\ge$0.919), but scores lower on schema references (0.710) and data dependencies (0.876; Table~\ref{tab:rq2_ders}).

\begin{table*}[t]
    \centering
    \caption{Design Element Retention Score (DERS) of the NL artifacts against the \enhancedUML{} reference. Claude Sonnet 4.6 scores explicit entailment as 1, partial entailment as 0.5, and absence or contradiction as 0.}
    \label{tab:rq2_ders}
    \small
    \begin{tabular}{lrrrrrrr}
    \toprule
    \textbf{Artifact} & \textbf{Overall} & \textbf{Step Intents} & \textbf{API Bindings} & \textbf{Schema Refs.} & \textbf{Branch Cond.} & \textbf{Rule Actions} & \textbf{Data Dep.} \\
    \midrule
    Raw NL & 0.917 & 0.994 & 0.908 & 0.710 & 0.919 & 0.989 & 0.876 \\
    Spec-driven NL & 0.818 & 0.987 & 0.928 & 0.634 & 0.859 & 0.793 & 0.768 \\
    \bottomrule
\end{tabular}
\end{table*}

\paragraph{Specification refinement does not ensure detail preservation}
Spec-driven NL has lower Micro CPR than Raw NL by 16.7 percentage points under Opus and 17.9 under Sonnet, while consuming more tokens. DERS likewise shows lower rule-action coverage (0.989 to 0.793) and data-dependency coverage (0.876 to 0.768), while intents and API bindings remain largely retained. In this evaluated workflow, organizing requirements into specifications and plans does not ensure preservation of implementation details.

\paragraph{Missing schema details can trigger costly repair}
An inspected \emph{HandleClearingReceipt} run illustrates the consequences: Raw NL has high overall DERS (0.943), but lower schema-reference coverage (0.548). The agent guesses an unqualified \texttt{GetClearingReceiptRequest}, then uses compiler errors to discover the required \texttt{mmpayincomesplitclearingao::} namespace. During repair, it removes correct data assignments and makes further edits to restore them. At the limit of 50 agent LLM calls, the agent had made 38 edit calls and four compilation attempts without achieving a successful compilation. An Enhanced UML run retaining the schemas completes with 10 edits and four compilations.

\textbf{Takeaway.}
The evaluated Enhanced UML workspaces yield higher correctness at lower token cost. Artifact and trace analyses point to preserved implementation details as a contributing factor; the comparison does not isolate UML notation from information completeness.

\subsection{RQ3: Execution Efficiency}
\label{sec:rq3}

\paragraph{Setting}
To characterize execution cost, we compare all five harnesses using the same analyzed runs as RQ1. The comparison concerns complete harness configurations; trace analysis identifies associated interaction patterns without isolating the causal effect of individual tools or protocols. RQ3 reports handler-macro means: we first average analyzed runs within each handler, then weight the 15 handlers equally.

\begin{figure}[t]
    \centering
    \includegraphics[width=\columnwidth]{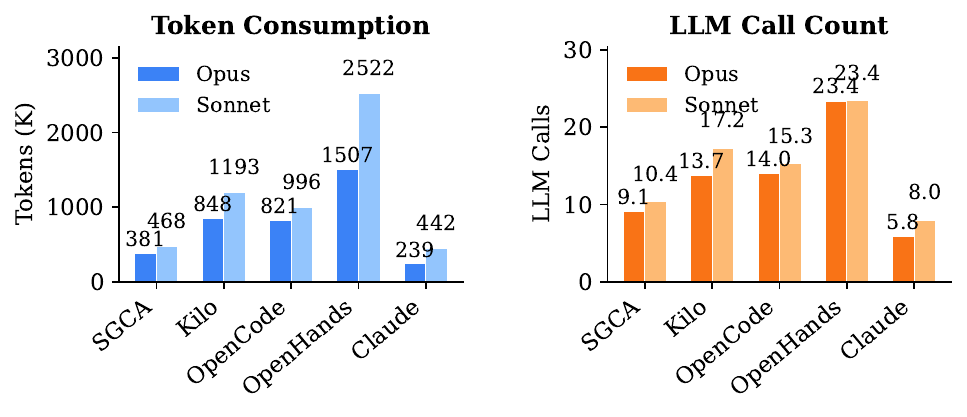}
    \caption{Handler-macro mean token consumption and LLM calls for the RQ1 cohort under a fixed \enhancedUML{} input. Each harness--model configuration has 75 runs, except OpenHands--Opus and Claude Code--Opus (71 each).}
    \label{fig:rq3_efficiency_overall}
\end{figure}

\paragraph{Claude Code and \agentname{} use the fewest tokens}
Claude Code and \agentname{} use the fewest tokens under both models (Figure~\ref{fig:rq3_efficiency_overall}), with \agentname{} achieving higher Micro CPR (Table~\ref{tab:rq1-overall}). Under Sonnet, however, Kilo Code and OpenCode attain higher Micro CPR than \agentname{} (0.969/0.983 vs. 0.920), at 2.55/2.13$\times$ its token cost. Thus, \agentname{} combines low token consumption with high correctness, but does not maximize correctness under every model.

\paragraph{Orchestration contributes interactions beyond editing}
Under Opus, both harnesses average 1.2 edits per run (Table~\ref{tab:rq3_canvas_cc_trace}). \agentname{} additionally records 4.9 calls for workspace initialization, task tracking, and completion, plus 1.4 more specification reads. These actions account for part of the interaction gap despite similar editing activity.

\begin{table}[t]
\centering
\caption{Selected trace categories for \agentname{} and Claude Code. Counts are handler-macro means over analyzed Opus runs; tool-call totals include unlisted actions.}
\label{tab:rq3_canvas_cc_trace}
\small
\begin{tabular}{lrr}
\toprule
\textbf{Observed action} & \textbf{\agentname{}} & \textbf{Claude Code} \\
\midrule
Protocol (fetch/todo/done) & 4.9 & 0.0 \\
Specification/top-level reads & 14.0 & 12.7 \\
Edit & 1.2 & 1.2 \\
Compile & 1.0 & 1.3 \\
Total tool calls & 23.8 & 17.7 \\
LLM calls & 9.1 & 5.8 \\
\bottomrule
\end{tabular}
\end{table}

\paragraph{Retrieval and verification add further overhead}
Under Opus, Kilo Code and OpenCode use 2.15--2.23$\times$ \agentname{}'s tokens, with repeated read--edit--compile cycles and persistent state tracking; OpenHands uses 3.95$\times$. In one OpenHands--Opus \emph{HandleClearingReceipt} trajectory, reviewing the code after successful compilation requires two extra reads because the tool returns only part of the file. The agent then recompiles without intervening code changes.

\textbf{Takeaway.}
With the same prepared design, harnesses exhibit different correctness--cost tradeoffs. Traces locate overhead in orchestration, retrieval, and verification, but do not isolate the effects of individual harness design choices on execution cost.

\subsection{RQ4: Context Management Strategy}
\label{sec:rq4}

\paragraph{Setting}
We compare Selective Context Pruning with chronological summarization within \agentname{}, holding the input, coding model, and tools fixed, with compression triggered at 60\% of a 200K-token context window. Pruning removes model-selected tool results and retains unselected results verbatim. The baseline uses the same model to summarize the oldest half of eligible contiguous groups of complete tool-call/result pairs, preserving the original request and most recent 30\% of message blocks (at least four). Each run has a budget of 50 agent LLM calls. Auxiliary summarization calls do not count toward this limit, but their calls and tokens are included in the reported totals.

We conduct RQ4 independently of RQ1, rerunning two context-intensive handlers (\emph{ActivatePayScore} and \emph{HandleClearingReceipt}) with Opus and Sonnet five times per strategy--model--handler combination (40 new runs).

\begin{table}[t]
    \centering
    \caption{Context Pruning (P) vs. Summarization (S) on ActivatePayScore (APS) and HandleClearingReceipt (Clear). CPR is the mean run-level CPR within each cell under a budget of 50 agent LLM calls; tokens (Tok) are in thousands. LLM includes agent and summarization calls. Ed (Edit) and Cmp (Compile) are mean tool calls.}
    \label{tab:rq4-context}
    \begin{tabular}{@{}lccccccc@{}} %
    \toprule
    \textbf{Task} & \textbf{Strategy} & \textbf{SPR} & \textbf{CPR} & \textbf{Tok.} & \textbf{LLM} & \textbf{Ed.} & \textbf{Cmp.} \\
    \midrule
    \multicolumn{8}{@{}l}{\textit{Opus}} \\ %
    \midrule
    \multirow{2}{*}{APS} & P & 0.600 & 0.944 & 1{,}906 & 28.8 & 8.0 & 1.4 \\
                             & S & 0.200 & 0.950 & 2{,}015 & 37.6 & 13.2 & 2.6 \\
    \cmidrule{1-8}
    \multirow{2}{*}{Clear} & P & 1.000 & 1.000 & 1{,}207 & 19.8 & 3.8 & 1.4 \\
                             & S & 1.000 & 1.000 & 1{,}183 & 24.4 & 4.6 & 1.4 \\
    \midrule
    \multicolumn{8}{@{}l}{\textit{Sonnet}} \\
    \midrule
    \multirow{2}{*}{APS} & P & 0.000 & 0.778 & 1{,}110 & 18.4 & 2.0 & 1.0 \\
                             & S & 0.000 & 0.472 & 2{,}225 & 44.2 & 6.2 & 1.8 \\
    \cmidrule{1-8}
    \multirow{2}{*}{Clear} & P & 1.000 & 1.000 & 1{,}621 & 21.8 & 3.4 & 1.2 \\
                             & S & 0.800 & 0.800 & 2{,}207 & 43.2 & 12.6 & 2.6 \\
    \bottomrule
    \end{tabular}
    \end{table}

\paragraph{Cost savings concentrate under Sonnet}
Pruning uses 0.77$\times$ the aggregate tokens and 0.59$\times$ the LLM calls of summarization (Table~\ref{tab:rq4-context}), but the savings depend on the model. Under Sonnet, token usage falls to 50--73\% and LLM calls to 42--50\% of the baseline, with higher CPR on both handlers under the same budget. This substantial token reduction is not observed under Opus: pruning uses 0.95$\times$ the tokens on \emph{ActivatePayScore} and 1.02$\times$ on \emph{HandleClearingReceipt}, with comparable CPR (0.944 vs. 0.950, and 1.000 for both). Opus LLM calls fall to 0.77--0.81$\times$ when summarization calls are included, and \emph{ActivatePayScore} SPR differs (0.60 vs. 0.20). Across both models, pruning versus summarization yields 0.931 versus 0.806 mean CPR and 65\% versus 50\% mean SPR. The aggregate correctness advantage is concentrated under Sonnet; the Opus comparison remains mixed.

\paragraph{Case study: loss of a still-needed response schema}
In a Sonnet run for \emph{ActivatePayScore}, the agent initially reads the full \texttt{FaceVerifyParams} schema. Chronological compression replaces this early read before implementation and the summary omits its field definitions. The agent generates nonexistent \texttt{set\_package\_sign} and \texttt{set\_user\_uin} calls, then treats the schema as unavailable and guesses alternative field names after compilation fails. Rereading the requirements recovers \texttt{biz\_extra\_info} and \texttt{biz\_extra\_info\_sign}; the agent repairs the assignments and subsequently compiles successfully. This case links missing, still-needed contracts to guessing and repair in the evaluated pipeline, without isolating chronological selection from input truncation.

\paragraph{Premature information loss can offset compression savings}
The case suggests a mismatch between the age of information and its remaining role in implementation: contracts read early may still govern unfinished steps. Compressing these contracts can reduce the immediate context size while creating later costs for retrieval and repair. Selective pruning may avoid those costs by retaining relevant specifications verbatim. Its advantage therefore depends on whether summarization disrupts subsequent implementation, rather than on context reduction alone. The comparable Opus token costs show that this potential advantage does not translate into consistent savings across models.

\textbf{Takeaway.}
Domain-specific task structure provides a basis for designing targeted context compression algorithms. In \sysname{}, workflow steps, dependencies, and implementation progress can guide what to retain or discard. Context management should preserve the contracts needed by unfinished work and reclaim space from information that no longer serves the remaining task.

\section{Discussion}
\label{sec:discussion}

\subsection{Practical Challenges}

\paragraph{Design expression and static checking}
Designs must remain readable to engineers while specifying the details needed for implementation. RQ2's missing schema details and RQ1's ambiguous rules illustrate two distinct needs: checking structural completeness and clarifying intended behavior. Static checks could detect unresolved API or field references, missing input sources, and incompatible data edges before generation. Natural-language rules require additional scrutiny: requirements-smell detection~\cite{femmer2017requirements} and interactive clarification~\cite{mu2024clarifygpt} could help designers resolve ambiguities that structural checks cannot identify.

\paragraph{Integration and defect diagnosis}
Reviewers must determine whether a failure originates in the design or its implementation: incorrect rules and dependencies should be corrected before regeneration, while failures to implement an adequate design call for code repair. Fixing code alone can leave a design defect unresolved. Conversely, accepted code edits create a maintenance obligation: subsequent generation should preserve those edits or expose conflicts, motivating explicit support for design--code synchronization.

\subsection{Future Work}

Having examined generation from prepared designs, we next aim to investigate how to integrate this approach into existing development workflows and improve overall development efficiency.

\paragraph{Assisted design generation (vibe design)}
Assistants could translate natural-language requests into candidate models, bind them to enterprise concepts and APIs, and refine them through designer feedback. This would extend LLM assistance to expressing the design that guides implementation. Semantic errors in LLM-generated UML~\cite{camara2023assessment} motivate combining structural checks with explicit confirmation of business rules. Evaluation should measure whether reduced authoring effort outweighs the effort to inspect and correct proposed designs.

\paragraph{Design recovery from existing code}
For existing systems without designs suitable for generation, code analysis, interface metadata, tests, and LLM interpretation could recover candidate workflows, contracts, and dependencies. Engineers would need to distinguish intended behavior from defects and historical workarounds before accepting these models. Evaluation should assess both behavioral coverage and the review effort required to make recovered designs usable.

\paragraph{Bidirectional design--code synchronization}
Changes may originate in either the design or the generated implementation. Model--code correspondences and change-impact analysis could identify affected elements, preserve accepted implementation edits, and expose conflicting changes for review. Longitudinal studies should examine whether this support maintains consistency as both artifacts evolve, including the effort needed to resolve conflicts.

Future studies should measure design preparation, code review and repair, and maintenance effort alongside generation cost. Analyzing manual clarifications and code revisions would help identify where assistance is most useful and which tasks benefit from the workflow.

\section{Threats to Validity}
\label{sec:threats}

\noindent\textbf{Internal validity.}
Repeated runs characterize LLM variability, with paired tests for artifact comparisons. RQ1/RQ3 evaluate each configuration using five runs before infrastructure exclusions. Excluding documented infrastructure failures leaves only one run for OpenHands--Opus on \emph{ActivatePayScore} and Claude Code--Opus on \emph{HandleClearingReceipt}, limiting estimates for these cells; no runs are excluded based on correctness or token cost. Using two developers' artifacts does not eliminate sensitivity to expertise, writing style, and consulted materials. The Spec-driven NL results also depend on the artifact-generation model and the developer's clarification responses. RQ2 compares artifacts that differ in information completeness and localization as well as notation, so it does not isolate representation or individual enhancements. Harnesses likewise differ in several features; trajectory analysis associates execution patterns with overhead without establishing each feature's independent effect.

\noindent\textbf{Construct validity.}
Pre-existing unit tests may omit relevant behaviors, and correctness and lint results do not establish readability or maintainability. DERS uses one LLM judge without human validation. Token and call counts measure generation after design preparation and exclude the effort to construct or refine class and sequence diagrams, review results, and maintain designs, limiting conclusions about overall productivity. Telemetry measures participation and acceptance of generated changes during internal testing, not the extent of subsequent modification or whether the code was merged or deployed. Assisted design creation, automated design recovery, and bidirectional synchronization remain outside the evaluated capabilities.

\noindent\textbf{External validity and scope.}
The benchmark covers 15 handlers from one payment platform and two models from one family; the context ablation covers two handlers. Repeated runs capture variation within these tasks but do not broaden the sample. The approach benefits from established UML modeling practices and domain expertise, explicit workflows, stable API contracts, and dependencies that can be localized before generation. Algorithmic tasks or repository-wide changes may require other representations, retrieval, or exploratory tools. Generalization therefore requires replication across tasks, organizations, and model families.

\section{Conclusion}
\label{sec:conclusion}

We presented \textsc{\sysname}, which connects Enhanced UML designs to LLM-based generation of transactional business logic. An offline evaluation regenerating 15 handlers from prepared designs shows high functional correctness across several harnesses and higher observed CPR and lower token consumption than the evaluated natural-language artifacts. These results support the feasibility of generation from explicit designs. Future work will explore how to better integrate \textsc{\sysname} into existing development workflows and improve overall development efficiency.

\section*{Data Availability}
\label{sec:data-availability}

The \sysname{} implementation and original industrial benchmark are proprietary and cannot be released. Our artifact provides evaluation records, analysis and plotting scripts, and a fictional design-to-code example with its workspace: \url{https://github.com/lucky20020327/CANVAS_artifact}. The example is separate from the industrial benchmark.

\clearpage

\bibliographystyle{IEEEtran}
\bibliography{IEEEabrv,src/ref}

\end{document}